\documentclass[twocolumn]{aastex701}

\hypersetup{linkcolor=red,citecolor=blue,filecolor=cyan,urlcolor=blue}
\usepackage{wrapfig}

\shorttitle{EP260321a/SN 2026gzf with JWST/NIRSpec+MIRI}
\shortauthors{Sears et al.}

\begin{document}

\author[0000-0001-8023-4912]{Huei Sears}
\email{huei.sears@rutgers.edu}
\affiliation{Department of Physics and Astronomy, Rutgers, the State University of New Jersey, 136 Frelinghuysen Road, Piscataway, NJ 08854-8019, USA}

\author[0000-0002-4022-1874]{Manisha Shrestha}
\email{manisha.shrestha@monash.edu}
\affiliation{School of Physics and Astronomy, Monash University, Clayton, Victoria 3800, Australia}
\affiliation{OzGrav: The ARC Centre of Excellence for Gravitational Wave Discovery, Clayton, Victoria 3800, Australia}

\author[0000-0003-3108-1328]{Lindsey A.\ Kwok}
\altaffiliation{NASA Hubble Fellow}
\email{lindsey.kwok@northwestern.edu}
\affiliation{Center for Interdisciplinary Exploration and Research in Astrophysics (CIERA), Northwestern University, Evanston, IL 60201, USA}

\author[0000-0002-7706-5668]{Ryan Chornock}
\email{chornock@berkeley.edu}
\affiliation{Department of Astronomy, University of California, Berkeley, CA 94720-3411, USA}
\affiliation{Berkeley Center for Multi-messenger Research on Astrophysical Transients and Outreach (Multi-RAPTOR), University of California, Berkeley, CA 94720-3411, USA}

\author[0000-0002-4391-6137]{Or Graur}
\email{or.graur@port.ac.uk}
\affiliation{Institute of Cosmology \& Gravitation, University of Portsmouth, Dennis Sciama Building, Burnaby Road, Portsmouth PO1 3FX, UK}
\affiliation{Department of Astrophysics, American Museum of Natural History, New
York, NY 10024, USA}

\author[0000-0002-3841-380X]{Saarah Hall}
\email{saarah@u.northwestern.edu}
\affiliation{Center for Interdisciplinary Exploration and Research in Astrophysics (CIERA), Northwestern University, Evanston, IL 60201, USA}
\affiliation{Department of Physics and Astronomy, Northwestern University, 2145 Sheridan Road, Evanston, IL 60208, USA}

\author[0000-0001-8738-6011]{Saurabh W. Jha}
\email{saurabh@physics.rutgers.edu}
\affiliation{Department of Physics and Astronomy, Rutgers, the State University of New Jersey, 136 Frelinghuysen Road, Piscataway, NJ 08854-8019, USA}

\author[0000-0002-2249-0595]{Natalie LeBaron}
\email{nlebaron@berkeley.edu}
\affiliation{Department of Astronomy, University of California, Berkeley, CA 94720-3411, USA}
\affiliation{Berkeley Center for Multi-messenger Research on Astrophysical Transients and Outreach (Multi-RAPTOR), University of California, Berkeley, CA 94720-3411, USA}

\author[0000-0001-7821-9369]{Andrew Levan}
\email{a.levan@astro.ru.nl}
\affiliation{Department of Astrophysics/IMAPP, Radboud University, 6525 AJ Nijmegen, The Netherlands}
\affiliation{Department of Physics, University of Warwick, Coventry, CV4 7AL, UK}

\author[0000-0003-4768-7586]{Raffaella Margutti}
\email{rmargutti@berkeley.edu}
\affiliation{Department of Astronomy, University of California, Berkeley, CA 94720-3411, USA}
\affiliation{Berkeley Center for Multi-messenger Research on Astrophysical Transients and Outreach (Multi-RAPTOR), University of California, Berkeley, CA 94720-3411, USA}
\affiliation{Department of Physics, University of California, 366 Physics North MC 7300, Berkeley, CA 94720, USA}

\author[0000-0002-9267-6213]{Jillian Rastinejad}
\email{jcrastin@umd.edu}
\altaffiliation{NASA Einstein Fellow}
\affiliation{Department of Astronomy, University of Maryland, College Park, MD~20742, USA}

\author[0000-0003-4102-380X]{David~J.~Sand}
\email{dsand@arizona.edu}
\affiliation{Steward Observatory, University of Arizona, 933 North Cherry Avenue, Tucson, AZ 85721-0065, USA}

\author[0000-0002-1161-3756]{Peter Scicluna}
\email{peter.scicluna@monash.edu}
\affiliation{School of Physics and Astronomy, Monash University, Clayton, Victoria 3800, Australia}
\affiliation{Centre for Astrophysics Research, Department of Physics, Astronomy and Mathematics, College Lane Campus, University of Hertfordshire, Hatfield AL10 9AB, UK}
\affiliation{Space Science Institute, 4750 Walnut Street, Suite 205, Boulder, CO 80301, USA}

\author[0000-0001-5510-2424]{Nathan Smith}
\email{nathansmith@arizona.edu}
\affiliation{Steward Observatory, University of Arizona, 933 North Cherry Avenue, Tucson, AZ 85721-0065, USA}

\author[0000-0002-1895-6639]{Moira Andrews}
\email{moira_andrews@ucsb.edu}
\affiliation{Las Cumbres Observatory, 6740 Cortona Dr, Suite 102, Goleta,
CA 93117-5575, USA}
\affiliation{Department of Physics, University of California, Santa Barbara, CA
93106-9530, USA}
\affiliation{Southeastern Universities Research Association, 1201 New York Ave NW, Suite 430, Washington, DC 20005, USA}
\affiliation{Astrophysics Science Division, NASA Goddard Space Flight Center, 8800 Greenbelt Rd, Greenbelt, MD 20771, USA}
\affiliation{Center for Research and Exploration in Space Science and Technology, NASA/GSFC, 8800 Greenbelt Rd, Greenbelt, MD 20771, USA}

\author[0000-0003-1892-3121]{Hajar Aziz}
\email{haziz005@ucr.edu}
\affiliation{Department of Physics and Astronomy, University of California, Riverside, 900 University Avenue, Riverside, CA 92521, USA}

\author[0000-0003-4800-2737]{Stan~Barmentloo}
\email{s.barmentloo@outlook.com}
\affiliation{The Oskar Klein Centre, Department of Astronomy, Stockholm University, AlbaNova, SE-10691 Stockholm, Sweden}

\author[0000-0002-3739-0423]{Elinor L. Gates}
\email{egates@ucolick.org}
\affiliation{University of California Observatories/Lick Observatory, Mount Hamilton, CA 95140, USA}

\author[0000-0002-0832-2974]{Griffin Hosseinzadeh}
\email{ghosseinzadeh@ucsd.edu}
\affiliation{Department of Astronomy \& Astrophysics, University of California, San Diego, 9500 Gilman Drive, MC 0424, La Jolla, CA 92093-0424, USA}

\author[0000-0002-9454-1742]{Brian~Hsu}
\email{bhsu@arizona.edu}
\affiliation{Steward Observatory, University of Arizona, 933 North Cherry Avenue, Tucson, AZ 85721-0065, USA}

\author[0000-0001-9695-8472]{Luca~Izzo}
\email{luca.izzo@inaf.it}
\affiliation{INAF, Osservatorio Astronomico di Capodimonte, Salita Moiariello 1, I-80131, Naples, Italy}

\author[0000-0001-8005-4030]{Anders Jerkstrand}
\email{anders.jerkstrand@astro.su.se}
\affiliation{The Oskar Klein Centre, Department of Astronomy, Stockholm University, AlbaNova, SE-10691 Stockholm, Sweden}

\author[0009-0003-0670-5474]{Theresa~C.~Marlin}
\email{tmarlin@ucolick.org}
\affiliation{University of California Observatories/Lick Observatory, Mount Hamilton, CA 95140, USA}

\author[0000-0001-5108-0627]{Antonio Martin-Carrillo}
\email{antonio.martin-carrillo@ucd.ie}
\affiliation{School of Physics and Centre for Space Research, University College Dublin, Belfield D04 V1W8, Dublin, Ireland}

\author[0009-0006-5947-2346]{Anjali~Moore}
\email{amoor066@ucr.edu}
\affiliation{Department of Physics and Astronomy, University of California, Riverside, 900 University Avenue, Riverside, CA 92521, USA}

\author[0000-0002-4470-1277]{Bernhard~M\"uller}
\email{bernhard.mueller@monash.edu}
\affiliation{School of Physics and Astronomy, Monash University, Clayton, Victoria 3800, Australia}

\author[0000-0002-0744-0047]{Jeniveve Pearson}
\email{j6pearson@ucsd.edu}
\affiliation{Department of Astronomy \& Astrophysics, University of California, San Diego, 9500 Gilman Drive, MC 0424, La Jolla, CA 92093-0424, USA}

\author[0009-0008-2020-2319]{Gaurav~Pundir}
\email{gpund001@ucr.edu}
\affiliation{Department of Physics and Astronomy, University of California, Riverside, 900 University Avenue, Riverside, CA 92521, USA}

\author[0009-0003-9906-2745]{Tamojeet~Roychowdhury}
\email{tamojeet@berkeley.edu}
\affiliation{Department of Astronomy, University of California, Berkeley, CA 94720-3411, USA}

\author[0000-0001-8073-8731]{Bhagya~M.~Subrayan}
\email{bsubrayan@arizona.edu}
\affiliation{Steward Observatory, University of Arizona, 933 North Cherry Avenue, Tucson, AZ 85721-0065, USA}

\author[0000-0002-7978-7648]{Christina C. Th\"one}
\email{christina.thoene@gmail.com}
\affiliation{E. Kharadze Georgian National Astrophysical Observatory, Mt. Kanobili, Abastumani 0301, Adigeni, Georgia}

\author[0000-0002-0832-2974]{Sergiy S. Vasylyev}
\email{svasylyev@ucsd.edu}
\affiliation{Department of Astronomy \& Astrophysics, University of California, San Diego, 9500 Gilman Drive, MC 0424, La Jolla, CA 92093-0424, USA}

\author[0000-0001-8764-7832]{J\'ozsef Vink\'o}
\email{vinko@konkoly.hu}
\affiliation{HUN-REN CSFK Konkoly Observatory, Konkoly Thege Miklos ut 15-17, Budapest, 1121, Hungary}
\affiliation{Department of Experimental Physics, University of Szeged, Dom ter 9, Szeged, 6720 Hungary}

\author[0009-0003-6743-0531]{Toe~Oo~Wai~Yan}
\email{toeoowaiyan@ucmerced.edu}
\affiliation{Department of Physics, University of California, Merced, CA 95343, USA}

\title{Late-time JWST Observations of the Shock Breakout Event EP260321a/SN 2026gzf: \\ Detection of He~I Emission and a Low-Metallicity Star Forming Region}

\correspondingauthor{Huei Sears}
\email{huei.sears@rutgers.edu}

\begin{abstract}
We present optical (Lick and SOAR) and JWST/NIRSpec+MIRI spectroscopic observations of EP260321a/SN 2026gzf, a broad-lined Type Ic supernova (SN Ic-BL) associated with X-ray SN shock breakout (SBO) emission, at a phase of 58 d post-explosion. The MIRI observations are dominated by emission from a coincident star-forming region that shows continuum and emission lines similar to 30 Doradus. The star-forming region associated with SN~2026gzf, however, does not show PAH emission, which suggests a lower metallicity than 30 Dor. The NIRSpec observations show broad similarity to those at a similar phase of SN 2024abup, a normal SN Ic-BL with no detected high-energy counterpart. By contrast, we identify He I emission at $2.058\ \mu$m and $4.295\ \mu$m. Strong He I absorption was detected in SN 2008D, the only other SN Ib/c with an observed SBO, and weak He I absorption has been tentatively suggested in spectral modeling of other SNe Ic-BL. This could indicate common progenitor pathways for explosions that produce X-ray SBO through a dense circumstellar medium. We also tentatively identify the carbon monoxide (CO) fundamental ro-vibrational mode at $\sim 4.6\ \mu$m. This would be the second such discovery in a SN Ic-BL (after SN~2024abup) and could imply that this SN subclass produces dust. SN~2026gzf shows additional spectroscopic differences compared to SN~2024abup, including features at the locations of predicted rapid neutron capture process emission lines, but these features can also be explained with standard SN nucleosynthesis.
\end{abstract}

\section{Introduction}
\label{sec:intro}

\setcounter{footnote}{0}

Massive stars ($M \gtrsim 8 \, M_{\odot}$) are predicted to end their lives as core-collapse supernovae (CCSNe). The first electromagnetic signature of this event is the SN `shock breakout' (SBO), which occurs when the radiation-mediated shock front reaches an optical depth, $\tau$, such that $\tau < c/\text{v}_s$, where v$_{s}$ is the shock speed \citep{Colgate1974, Falk1978, KleinChevalier1978, Imshennik1981, EnsmanBurrows1992, MatznerMcKee1999, NakarSari2010, Waxman2017, Graur2022_SNbook}.  This emission is expected to peak in the X-rays or extreme ultraviolet (or optical/UV, depending on the size of the progenitor star) and contains important information about the structure of the progenitor star and/or the immediate circumstellar material (CSM), if the SBO originates from the CSM.

The first X-ray shock breakout event, XRO 080109, was serendipitously detected with the Neil Gehrels Swift Observatory \citep{Soderberg2008}. XRO 080109 showed a $\sim400$~s burst of soft X-rays (0.3-10~keV) at $L_{X} \sim 10^{45}$~erg/s, and it was later followed by the Type~Ib/c SN~2008D \citep{Soderberg2008, Modjaz2009}. There have been other claimed X-ray shock breakout events in association to collapsar gamma-ray busts (GRBs), all associated with a broad-lined SN Ic (Ic-BL), such as GRBs 980425/SN~1998bw \citep{Wang_2007}, 031203/SN~2003lw \citep{Barniol_2015}, 060218/SN~2006aj (\citealt{Campana2006, Cobb2006, Modjaz2006, Pian2006, Sollerman2006, Wang2006}), and 100316D/SN~2010bh (\citealt{Bufano2011, Cano2011, Starling2011, Olivares2012, Bufano2012}).  These events are sometimes referred to as `X-ray Flashes' (XRFs) or `low luminosity GRBs' (LLGRBs), wherein the event is GRB-like (i.e., a power-law X-ray spectrum, achromatic afterglow-like decay, association with a SN Ic-BL); however, the initial prompt emission is seen in the X-rays rather than the gamma-rays.  For the above-listed events (and listed references), the claim of X-ray SBO is often based on a low significance detection of a soft X-ray thermal component and the overall low X-ray/gamma-ray luminosity of the event; there is no census yet on the origins of these events.

The Einstein Probe (EP), or Tianguan mission, launched in 2024 and is a soft X-ray facility (0.4$-$4.0~keV) with a wide instantaneous field of view of 3850 deg$^2$ \citep{einstein}. This energy range and its wide field of view make the EP an ideal facility to detect elusive SN SBO, which is predicted to peak in the soft X-rays \citep{Soderberg2008}. On March 21, 2026, at 12:30:18 UTC, EP260321a was discovered by the EP, displaying a low-luminosity (L$_{\text{0.3-10 keV, peak}} \sim 1 \times 10^{45}$~erg/s) thermal X-ray spectrum, leading to its identification as an X-ray SBO \citep{Yuan2026}. This X-ray source was quickly localized to a nearby galaxy at $z = 0.0343$, and an optical counterpart was detected in coincidence with a known variable source and a bright, blue star-forming region \citep{Chen2026}. The optical counterpart was spectroscopically classified as a SN Ic-BL, referred to as SN~2026gzf \citep{Rastinejad2026}. 

EP260321a additionally marks just the second, uncontested, X-ray SBO event.\footnote{A third likely X-ray SBO candidate, EP261010a, was announced through GCN notices \citep{EP261010_GCN}.} There have been many studies about the origins and nature of EP260321a/SN 2026gzf \citep{Chen2026, Dai2026, Hu2026, Li2026, MartinCarrillo2026, Oconnor2026, Rastinejad2026, Suzuki2026, Wen2026, Wu2026,Yuan2026, Zhu2026}. Shared by these studies is an emerging picture where the X-ray emission breaks out of a dense shell of CSM followed by an early-time optical excess, caused by the interaction of the SN shock front with the CSM \citep{Yuan2026, Chen2026, MartinCarrillo2026, Hu2026, Suzuki2026}. The distance and mass of the CSM shell vary across these studies, but are on the order of $M_{\text{CSM}} \sim 10^{-5}$ -- $10^{-2} M_{\odot}$ at a distance of $r_{\text{CSM}}\sim 10^{13}$~cm. Gamma-ray, radio, and later-time X-ray upper limits rule out an on-axis jet to an isotropic energy $E_{\text{iso}} < 10^{42}$ erg and an off-axis jet to angles of $\theta > 45 \deg$ \citep{Rastinejad2026, Oconnor2026, Yuan2026}. Optical/NIR spectropolarimetric measurements at 4.6 and 16.5~days (observer-frame) post-explosion show no evidence for continuum polarization, consistent with a spherical explosion; however, the~16.5 day observations show a polarization of $1.6\%$ at the Ca~II NIR triplet at $\sim 0.85 \mu$m \citep{Wen2026}. The polarization of the Ca~II lines indicates energy injection from a choked jet \citep{Wen2026}, consistent with the aforementioned constraints on a relativistic jet. Finally, SN~2026gzf is observed to be coincident with a bright, blue star-forming region, also seen in pre-explosion imaging \citep{Oconnor2026, Chen2026, Rastinejad2026}. Highly resolved MUSE imaging of the underlying bright, blue star-forming region shows it is split into two, with SN~2026gzf offset between them by $\sim 20$ pc \citep[Figure~\ref{fig:wavelengthoverlap} and][]{MartinCarrillo2026}.

Another motivation to study SNe Ic-BL is their potential as an astronomical site for the production of rapid neutron capture ($r$-process) elements. The binary neutron star merger GW170817 is the only confirmed $r$-process site \citep[see ][for a review]{Abbott2017, Margutti_Chornock_2021}, but measurements of chemical abundances in Milky Way halo stars and dwarf galaxies suggest the need for another channel that can produce these elements on a shorter timescale than binary neutron star mergers \citep[e.g.,][]{Cote2019, Thielemann2026}. Magnetar giant flares \citep{Cehula2024,Patel2025, Zhong2026}, magnetar-powered SNe \citep{Winteler2012, Halevi2018, Grimmett2021}, and collapsar SNe (the latter two of which can be observationally classified as SNe Ic-BL) are some of the leading alternative channels for the production of $r$-process elements \citep{Siegel_2019, Brauer2021, Barnes_2022, Ricigliano_2025}. Some theoretical works, however, question the ability for standard collapsar SNe to produce a sufficient amount of neutron-rich ejecta \citep[e.g., ][]{Just_2015,Fujibayashi_2020, Miller_2020, Issa_2025, Issa2026}.

There have been limited observational studies in the search for $r$-process nucleosynthesis in SNe Ic-BL. \cite{Anand2024} present a systematic photometric study of 25 SNe Ic-BL, and find no evidence for $r$-process nucleosynthesis when compared to the models of \cite{Barnes_2022}. \cite{Rastinejad2024} present a photometric sample of four SNe Ic-BL associated with long GRBs observed with the Hubble Space Telescope and similarly find no evidence for $r$-process nucleosynthesis.  Finally, \cite{Shrestha2026} present JWST/NIRSpec+MIRI observations of SN Ic-BL 2024abup, which was discovered with no high-energy counterpart at a distance of 23.3 $\pm$ 1.6 Mpc ($z = 0.00582$). They find emission lines coincident with expected $r$-process emission, though also coincident with standard SN emission lines.

In this paper, we present optical and JWST/NIRSpec and MIRI/LRS observations of SN~2026gzf. In Section \ref{sec:observations}, we present the optical and NIR/MIR observations used in this work.  In Section \ref{subsec:lineIDs}, we identify NIR emission lines in SN~2026gzf and investigate possible $r$-process nucleosynthesis element production.  In Section \ref{subsec:30Dor}, we compare the JWST/MIRI spectrum to that of 30~Doradus (30~Dor).  In Section \ref{subsec:broadercontext}, we discuss the implications of our findings on the broader class of SNe Ic-BL and GRB-SNe. We assume an explosion time, T$_0$ = UT 2026-03-21T12:16:08 \citep{Yuan2026}, based on the initial detection of X-rays from the shock breakout. Throughout this work, we use `SN 2026gzf' to refer to all emission related to EP260321a/SN~2026gzf. We assume a flat $\Lambda$CDM cosmology where $H_0$ = 72~$\text{km s}^{-1} \text{ Mpc}^{-1}$ and $\Omega_M = 0.3$.

\section{Observations}
\label{sec:observations}

\subsection{JWST Imaging}
\label{subsec:JWSTspec}
Along with our JWST spectroscopic observations described below, we obtained a MIRI acquisition image in F560W with an exposure time of 178 s on UT 2026 May 18. We downloaded the Level 2b `MIR\_TACQ' calibrated image from the JWST archive, and we clearly detect a source coincident with the position of the SN. We compare this image to the Level 2b `MIR\_TACONFIRM' calibrated image and confirm that the detected acquisition image source is the same source that is placed in the MIRI slit. 

We perform aperture photometry on this source in the Level 2b `MIR\_TACQ' image using a circular radius of 4.705 pix (2.5$\times$ the FWHM of the F560W PSF).  We measure the background from a source-free region in the image and subtract this from the measured source photometry. For any `nan' pixels within the apertures, we set the flux value to be an average of the four immediately nearby pixels. Finally, we apply an encircled energy correction using a factor of 0.881.\footnote{\url{https://jwst-docs.stsci.edu/jwst-mid-infrared-instrument/miri-performance/miri-point-spread-functions\#MIRIPointSpreadFunctions-PSFFWHM}} We measure an apparent magnitude of $m_{F560W} = 19.95 \pm 0.03$~AB~mag.  We do not apply any extinction corrections to this measurement.  

\subsection{JWST Spectroscopy}
\label{subsec:JWSTspec}
\begin{figure}
    \centering
    \includegraphics[width=\columnwidth]{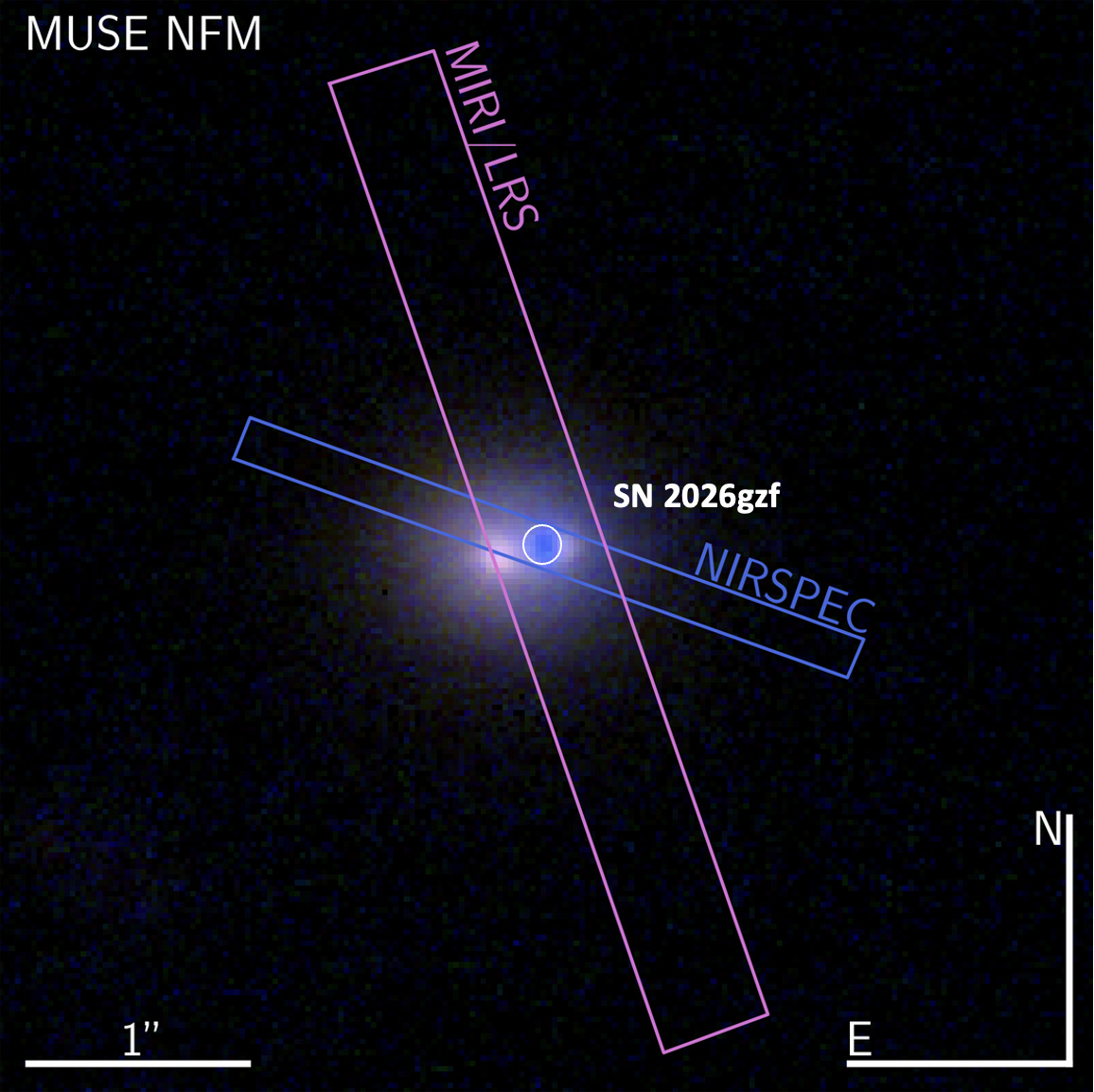}
    \includegraphics[width=\columnwidth]{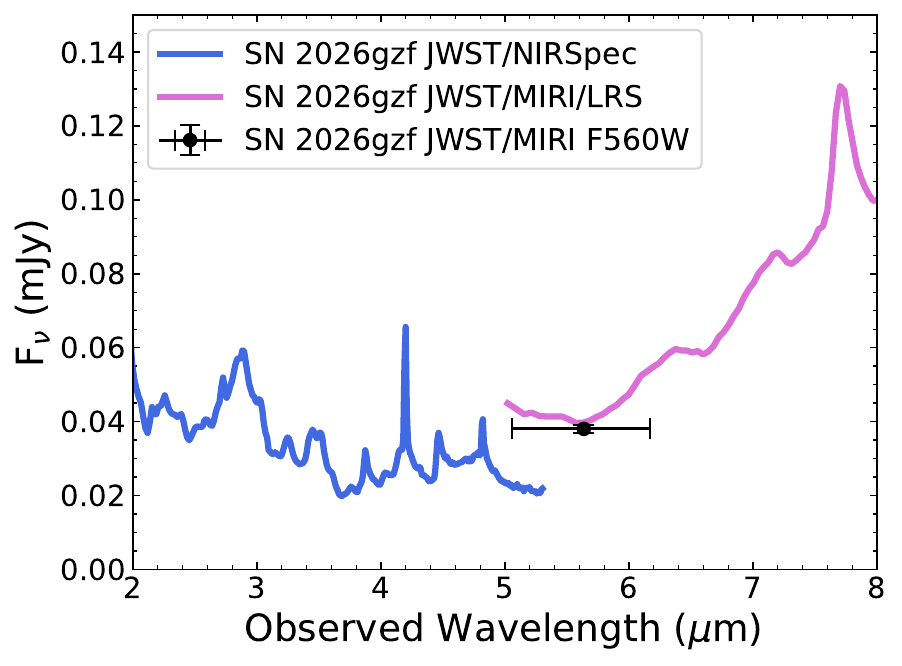}
    \caption{\textbf{Top:} The NIRSpec (cornflower blue) and MIRI (orchid) slits overlaid on a composite RGB MUSE image of SN 2026gzf and the coincident star-forming region \citep{MartinCarrillo2026}. The image is formed from line images at H$\beta$, and [O III] ($4959,\ 5007\AA$), and so highlights the star-forming regions, with the SN location indicated in the white circle. The region and the SN are co-located on the positional axis of the MIRI spectrum but are separated in the NIRSpec spectrum. \textbf{Bottom:} The automatic pipeline-produced Level 3 1D spectrum data products of NIRSpec (cornflower blue) and MIRI (orchid). The F560W MIRI acquisition photometry (black) is fainter than expected from the MIRI spectrum. These data are not corrected for Galactic extinction.}
    \label{fig:wavelengthoverlap}
\end{figure}

We present JWST/NIRSpec and JWST/MIRI/LRS spectroscopy (ID: DD 12602; PIs: H. Sears, L. Kwok, M. Shrestha) from UT 18 May 2026,  $\Delta t = 58 $ days, observer frame. The NIRSpec and MIRI spectra had exposure times of 2320 s and 13447 s, respectively, and were observed in the same visit. These spectra were reduced with the publicly accessible JWST pipeline \citep{jwst_reduction_pipeline}. We additionally apply a wavelength correction to the MIRI spectrum where $\lambda_{\text{MIRI, corrected}} = 0.99624 \times \lambda_{\text{MIRI}} + 0.0431$~$\mu$m, as shown in \cite{Kwok2025} Appendix A. There is a clear flux disagreement in the wavelength overlap region between the NIRSpec and MIRI spectra, where the MIRI spectrum is $\sim 2\times$ brighter than the NIRSpec data (Figure \ref{fig:wavelengthoverlap}). This flux disagreement is not seen in similar JWST NIRSpec+MIRI observations of SNe \citep[e.g., ][]{Kwok2026, Shrestha2026, DerKacy2026}, so it is therefore unlikely to be due to pipeline calibration errors. We compare the NIRSpec and MIRI slit widths and position angles to high-resolution MUSE H-$\beta$ and [O III] ($4959,\ 5007\AA$) imaging of the SN and star-forming region \citep{MartinCarrillo2026} in Figure \ref{fig:wavelengthoverlap}.  The position angles are such that the star-forming region is blended with the SN in the MIRI spectrum. In the NIRSpec spectrum, however, there is a clear trace of the SN. The JWST spectra of SN~2026gzf used in this paper can be found on MAST: \dataset[10.17909/4mmp-gt29]{http://dx.doi.org/10.17909/4mmp-gt29}.  

\begin{figure}
    \centering
    \includegraphics[width=\columnwidth]{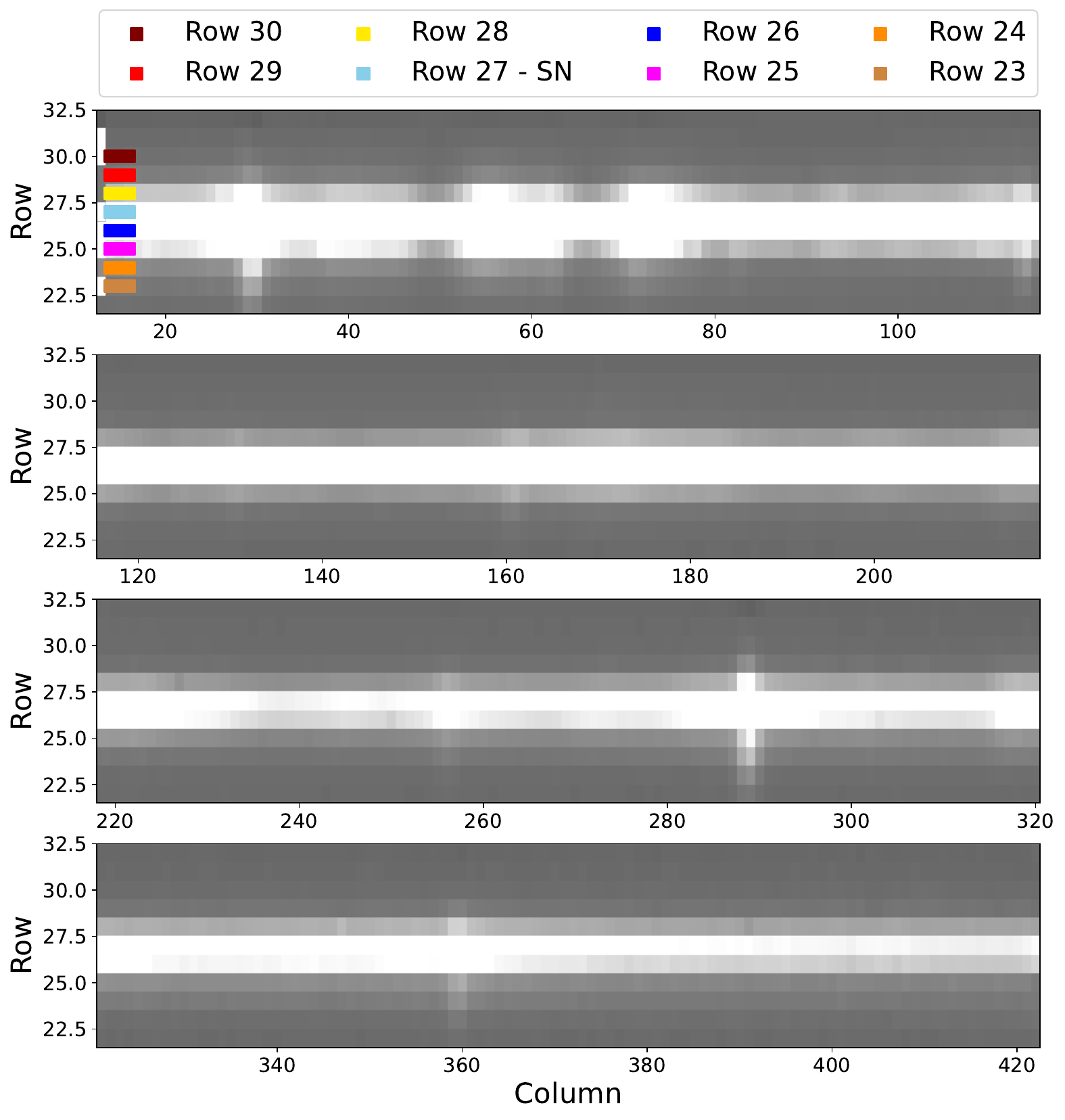}
    \includegraphics[width=\columnwidth]{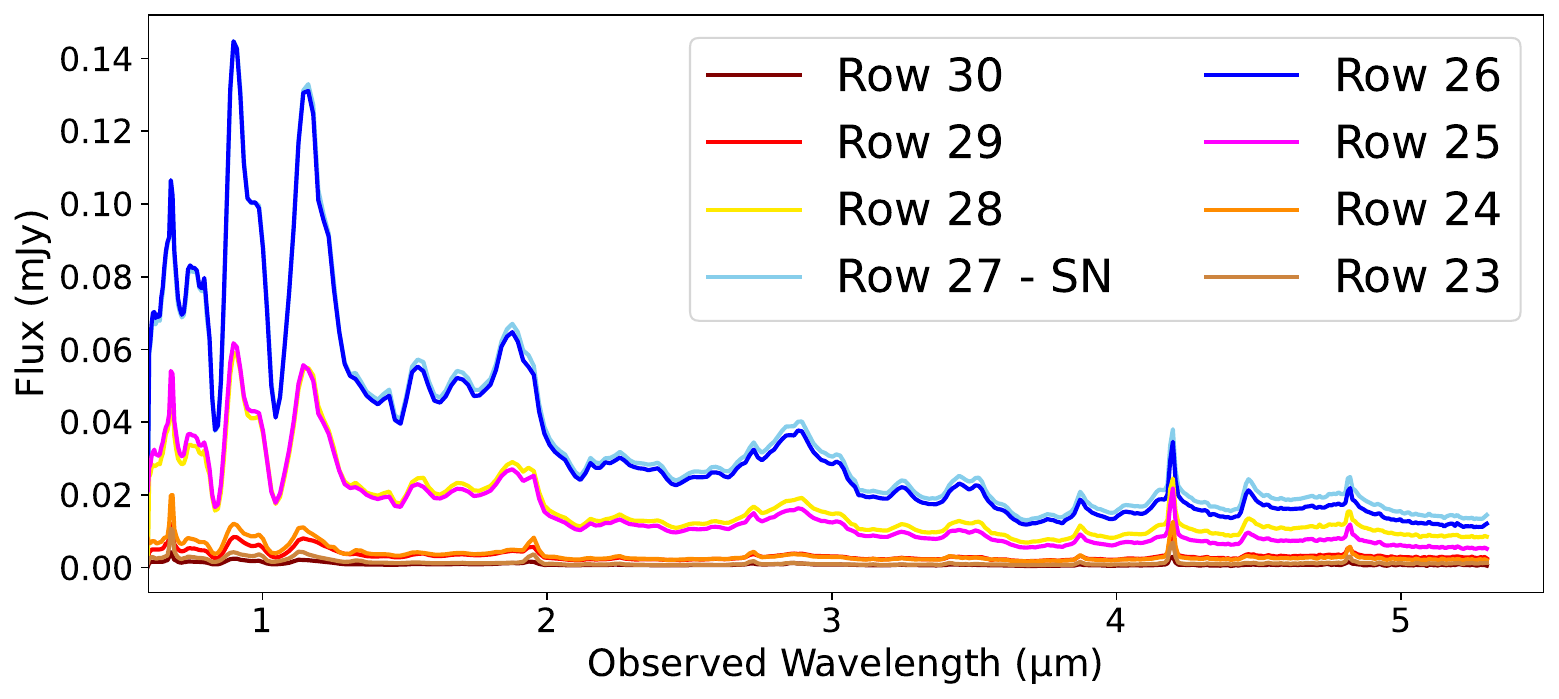}
    \caption{\textbf{Top:} The Level 3, 2D NIRSpec spectrum split across four panels. Rows 23 - 30 are marked with colored flags, which are labeled in the legend.  Row 27 is identified as the trace of the SN.  \textbf{Bottom:} Spectral extractions from the selected rows in the top panel. Rows 23 and 30 show minimal contamination from the SN while still showing narrow host emission.  These spectra are discussed in Section \ref{subsec:JWSTspec}.}
    \label{fig:nirspec_comp}
\end{figure}

We see several narrow lines in the NIRSpec spectrum of SN 2026gzf (Figures \ref{fig:wavelengthoverlap} and \ref{fig:nirspec_comp}), which we attribute to the underlying star formation region. To approximate the underlying emission, we use the Level~3 2D spectrum and the publicly accessible JWST pipeline \citep{jwst_reduction_pipeline} to re-extract the spectrum of the SN as well as a spectrum of nearby host emission. We show the Level~3 2D spectrum in Figure \ref{fig:nirspec_comp} with different spectral extraction positions marked and plotted.  We use Row 27 for the SN and Row 23 for the host galaxy, as this shows the weakest SN emission features, which are also sub-dominant to the strong narrow emission features. To fully remove the narrow feature at $\sim 4.1 \mu$m (selected as it is the brightest narrow feature) from the SN spectrum, we subtract 3$\times$ the host galaxy spectrum, and we adopt the resulting spectrum as our `host-subtracted' NIRSpec spectrum. We correct for extinction from the Milky Way assuming the extinction law from \cite{Cardelli1989} using the \texttt{extinction} package \citep{astropy:2013, astropy:2018, astropy:2022} and A$_{V} = 0.067 \pm 0.06$ mag \citep{SF2011}. \cite{MartinCarrillo2026} find E(B-V)$_{\text{host}} = 0$~mag using the Balmer decrement (H$\alpha$/H$\beta$) as a proxy for extinction at the site of the SN, and as such, we apply no host extinction correction. In any case, the near- and mid-infrared observations presented here are minimally affected by dust extintion. We show the host-subtracted SN spectrum in Figure \ref{fig:lineID}. 

\subsection{Optical Spectroscopy}
\label{subsec:optical_spec}
We obtained an epoch of optical spectroscopy on UT 2026 May 19 using the Kast spectrograph on the Shane 3\,m telescope at the Lick Observatory \citep{millerstone93}. This observation used a 600/4310 grism on the blue side, a D57 dichroic beam splitter, and the 600/7500 grating on the red side, along with a 2$\arcsec$ slit, resulting in $\sim$5\,\AA\ resolution over the range 3500--8750~\AA. The spectrum was taken at the parallactic angle to minimize slit losses caused by atmospheric dispersion \citep{Filippenko_PA}. We reduced the spectra with \texttt{PypeIt} \citep{pypeit:joss_pub} v1.18.1, following standard reduction procedures for the Kast spectrograph,\footnote{\url{https://pypeit.readthedocs.io/en/1.17.4/tutorials/kast_howto.html}} which includes telluric absorption correction through comparison with a standard star spectrum.

\begin{figure*}
    \centering
    \includegraphics[width=\textwidth]{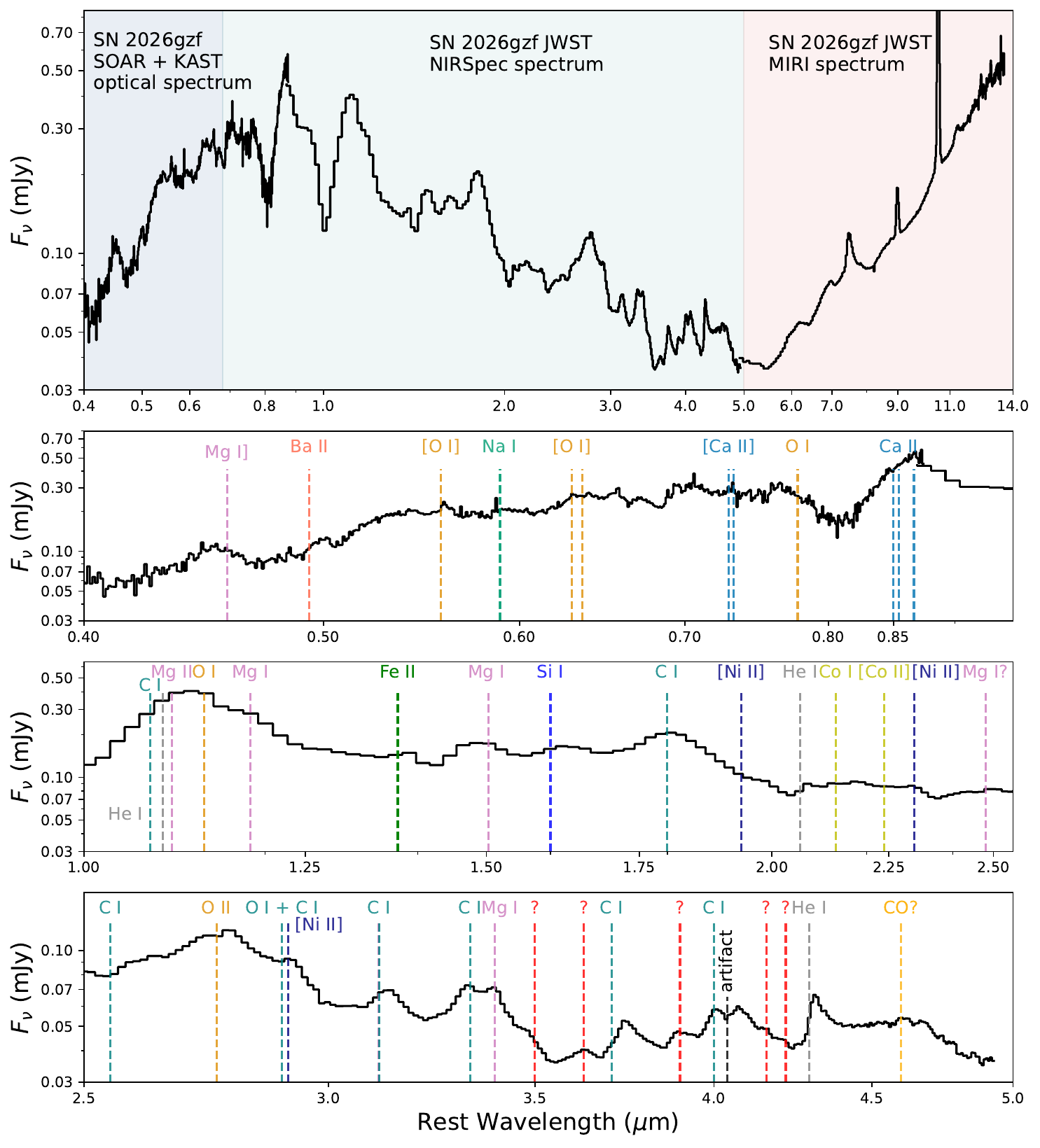}
    \caption{Spectrum of SN~2026gzf spanning optical (SOAR+Kast) to MIR (JWST) at +58 d post-explosion. The NIRSpec spectrum has been host-subtracted and the narrow optical features have been masked, as described in Section \ref{sec:observations}. A more detailed view of the optical and NIRSpec spectra is shown across the bottom three panels. There is an artificial absorption feature at 4.04 $\mu$m, which is a subtraction artifact. Potential contributions from various ions are shown with colored dashed lines. The steps taken to identify these features are discussed in Section \ref{subsec:lineIDs}.}
    \label{fig:lineID}
\end{figure*}

We also obtained optical spectra with the Goodman High Throughput Spectrograph \citep[GHTS;][]{Clemens2004} on the 4.1\,m Southern Astrophysical Research Telescope (SOAR) as part of the Public AEON Spectroscopic Survey for Transient Astronomy \citep[PASSTA;][]{Hosseinzadeh2025} program on May 20 and May 21, 2026. The GHTS optical spectra were obtained with the red camera, the 400\,l\,mm$^{-1}$ grating, and a 1.0\arcsec\ slit. They were reduced with a custom wrapper\footnote{\url{https://github.com/aravindpaz/SOAR_Pypeit_PASSTA}} around \texttt{PypeIt} v1.18.1 \citep{pypeit:joss_pub, pypeit:zenodo_v1181}. To improve the S/N, so as to search for faint spectral features, we combine the SOAR and Lick optical spectra taken over UT 2026 May 19, 20, and 21. We again correct for extinction from the Milky Way, assuming the extinction law from \cite{Cardelli1989} using the \texttt{extinction} package \citep{astropy:2013, astropy:2018, astropy:2022} and A$_{V} = 0.067 \pm 0.06$ mag \citep{SF2011}.  This combined optical spectrum is shown in Figure \ref{fig:lineID} with narrow features from underlying emission masked and in Figure \ref{fig:gzfvsabup} with all features shown.

\section{Analysis}
\label{sec:analysis}

\subsection{Optical and NIR Line identification}
\label{subsec:lineIDs}
SN~2026gzf exhibits broad and blended features in the optical and NIR which are characteristic of SNe Ic-BL and which make ion contribution difficult to separate. We start spectral feature identification by comparing to SN~2024abup, a nearby SN Ic-BL with a JWST/NIRSpec observation at an epoch of $\sim + 54$ d post-explosion \citep{Shrestha2026}, similar to the phase of our observations of SN~2026gzf. A \texttt{SUMO} NLTE spectral model \citep{Jerkstrand_2011_SUMOa,Jerkstrand_2012_SUMOb} of a helium star with M$_{\text{He, i}} = 12.0$ M$_{\odot}$ at an epoch of $\sim 60$~d is presented as a comparison for SN~2024abup in \cite{Shrestha2026}. We discover several similar features between SN~2026gzf and the \texttt{SUMO} model, such as the Ca~II triplet at $\sim 0.86~\mu$m and C~I at 1.80~$\mu$m; however, we also discover some unique spectroscopic features in SN~2026gzf. The comparison between the model-predicted lines and the optical and host-subtracted NIRSpec spectrum of SN~2026gzf is shown in Figure~\ref{fig:lineID}.

\citet{Dessart2025} present a nebular phase \texttt{CMFGEN} model of a SN~Ib, which assumes a He star explosion, similar to the parameters used in the \texttt{SUMO} model.  While the \texttt{CMFGEN} model is at a later epoch (200 d) than our observations of SN~2026gzf, we use it to identify early emergence of the predicted nebular-phase emission. Using the \texttt{CMFGEN} model, we identify the emission feature (or `shoulder') at $\sim$3.4 $\mu$m as Mg I at 3.396 $\mu$m, and [Ni II] at 1.939, 2.308, and 2.911~$\mu$m. There is an artificial absorption feature seen at 4.04 $\mu$m in Figure~\ref{fig:lineID}. We presume this `feature' to arise from a slight profile difference in the wings of the narrow feature between the actual underlying emission and what is observed in the nearby trace, as described in Section \ref{subsec:JWSTspec} and shown in Figures \ref{fig:wavelengthoverlap} and \ref{fig:nirspec_comp}. There are remaining lines at 3.50, 3.63, 3.90, 4.16, and 4.22~$\mu$m (marked in red in Figure~\ref{fig:lineID}) which we are unable to identify from the \texttt{SUMO} and \texttt{CMFGEN} models. Searches for identifications in the Atomic Line List\footnote{\url{https://linelist.pa.uky.edu/newpage/}} \citep{vanHoof2018} result in high energy-level transitions or exotic elements (e.g., [Zn IV] at 3.6244~$\mu$m); as such, we are unable to provide robust identifications for these features. Later phase observations may be able to map the evolution of these features, and detailed modeling may help identify them.

\begin{figure*}
    \centering
    \includegraphics[width=\textwidth]{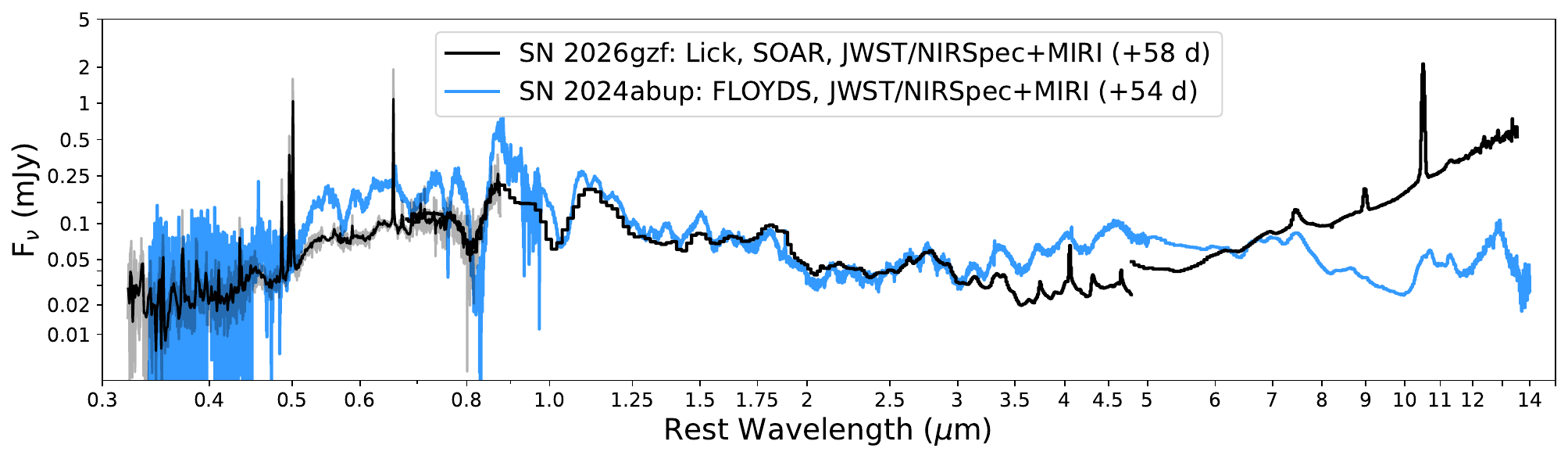}
    \caption{The optical-MIR SN~2026gzf spectrum (black) compared to that of the SN Ic-BL 2024abup \citep[blue,][]{Shrestha2026}.  The JWST spectra of SN~2026gzf are the archive L3 pipeline products and have not been host-subtracted for better comparison to the SN~2024abup spectra, which also include host contribution. The unbinned optical spectrum of SN~2026gzf is also shown (light grey). SN~2024abup has been flux-scaled to match SN~2026gzf at $2.4\ \mu$m. There are several emission features in common between the SNe; however, SN~2026gzf shows a different MIR spectral shape and excess.}
    \label{fig:gzfvsabup}
\end{figure*}

\subsubsection{CO and He I emission}
\label{subsubsec:COandHeI}

We compare our observations of SN~2026gzf to optical (FLOYDS) and NIR$+$MIR (JWST/NIRSpec $+$ MIRI/LRS) observations of SN~2024abup at an epoch of $\sim + 54$ d post-explosion \citep{Shrestha2026} in Figure~\ref{fig:gzfvsabup}, correcting for extinction following \cite{Shrestha2026}. We correct the observations of SN~2024abup for host galaxy and Milky Way extinction assuming the extinction law from \cite{Cardelli1989} using the \texttt{extinction} package \citep{astropy:2013, astropy:2018, astropy:2022} with E(B-V)$_{\text{host}} = 0.79 \pm 0.06$ mag and E(B-V)$_{\text{MW}} = 0.0296 \pm 0.0344$ mag \citep{Shrestha2026}.

\begin{figure}
    \centering
    \includegraphics[width=\columnwidth]{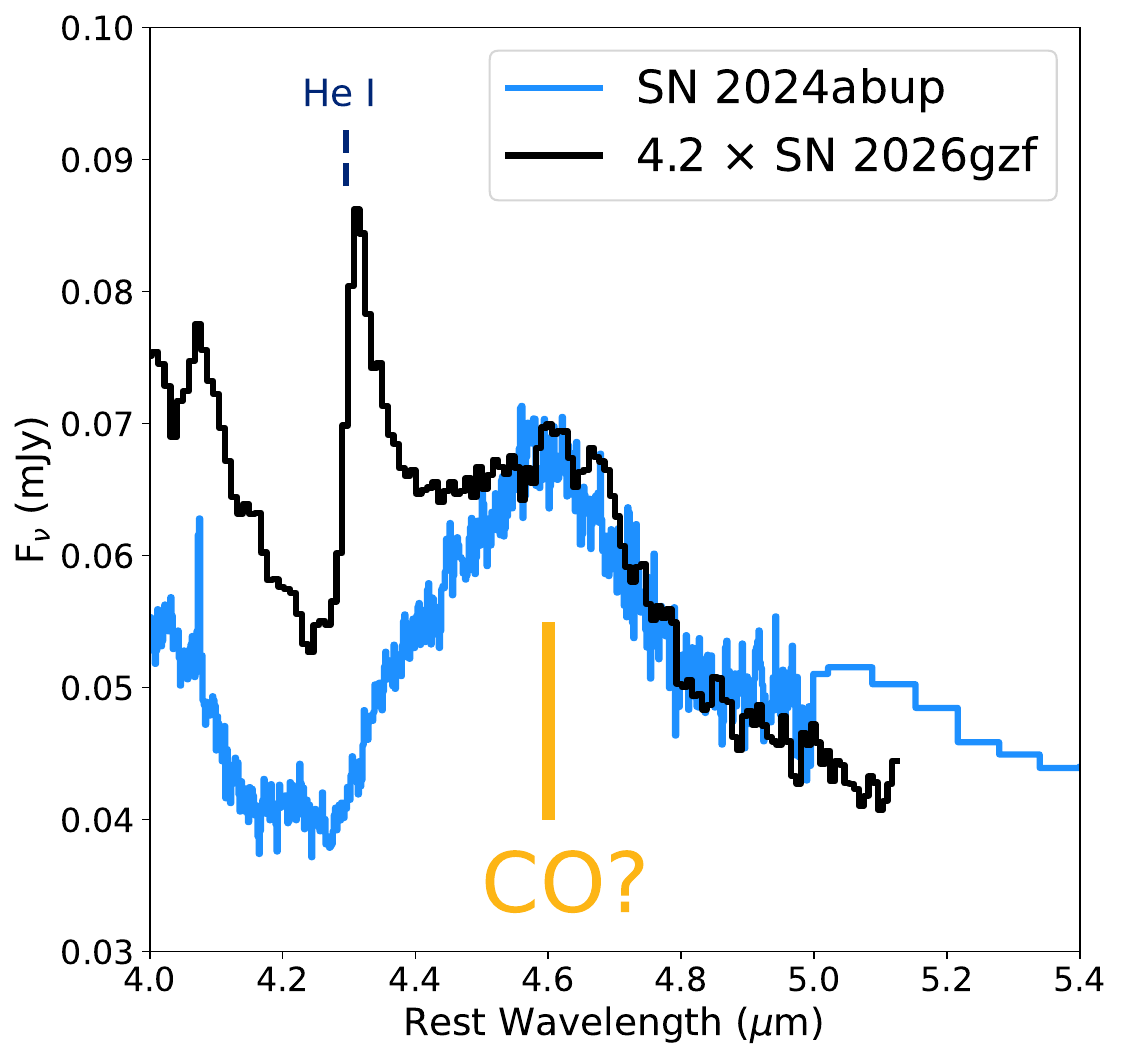}
    \caption{A zoom-in on the broad feature at $\sim 4.6\ \mu$m in SNe 2026gzf (black) and 2024abup (blue). This feature is identified as CO in \cite{Shrestha2026}. We identify the narrower emission line at $\sim 4.3\ \mu$m as He~I. The dashed He~I label is shown at velocity $v = 0$~km\,s$^{-1}$; however, the line is better centered at $v \sim +1500$~km\,s$^{-1}$, implying an asymmetric emission structure. We further discuss these line identifications in Section \ref{subsubsec:COandHeI}.}
    \label{fig:cofocus}
\end{figure}

The major NIR differences between SN~2026gzf and SN~2024abup appear between 3 to 5 $\mu$m: SN~2024abup shows a brighter continuum and a broad feature at $\sim 4.6\ \mu$m. SN~2024abup is located behind the dust lane of its host galaxy, which contributes continuum and polycyclic aromatic hydrocarbon (PAH) emission from $\sim 2-13\ \mu$m (see Figure 10 in \citealt{Shrestha2026}). We attribute the brighter continuum of SN 2024abup in this wavelength range to the host galaxy. The broad feature at $\sim 4.6~\mu$m in SN~2024abup is identified as the carbon monoxide (CO) fundamental band \citep{Shrestha2026}, which is commonly seen as a double-peaked emission feature with the fainter peak on the redder side at $\sim 4.85\ \mu$m \citep[e.g., Figure 4 of][]{Rho2024}. In SN~2026gzf, the emission at 4.6~$\mu$m is fainter than in SN~2024abup, but when we scale it to match the strength and depth of this feature in SN~2024abup, the broad features show remarkable similarity at the peak and red side of the feature (Figure \ref{fig:cofocus}). We do not, however, see the second peak of CO emission in SN~2026gzf nor do we see emission from other CO bands such as that at $2.4\ \mu$m \citep[although this feature is expected to be weaker, ][]{Spyromilio1989}, so we only tentatively identify this 4.6~$\mu$m feature as CO. The \texttt{SUMO} model of SN~2024abup estimates that $1.9 \times 10^{-5}$ M$_{\odot}$ of CO was produced in SN~2024abup. The comparison of the broad feature in Figure \ref{fig:cofocus} implies a similar line flux strength which in turn implies a similar CO mass fo SN~2026gzf. These mass estimates are consistent with expectations of CO production in stripped envelope SNe (\citealt{Liljegren2020}, see also \citealt{Shrestha2026}).

We observe a narrower emission line at $4.31\ \mu$m atop the blue side of the broad feature at $\sim 4.6\ \mu$m. We identify this as He~I at 4.295~$\mu$m, the strongest line at similar wavelengths predicted by the models for He star explosions in \cite{Dessart2025}. Although the continuum level is ambiguous, this feature could have a P Cygni profile with a strong absorption component. That might be difficult to explain physically, because we do not see P Cygni profiles for the other lines that are all emission dominated. The He I 2.0589~$\mu$m feature also shows a hint of blueshifted absorption, and both lines give similar absorption velocities of approximately -4500 km s$^{-1}$. Alternatively, if we assume a pure emission profile, we find a best-fit central velocity at $\sim 1500$~km\,s$^{-1}$ with a FWHM of $\sim 2000$~km\,s$^{-1}$. We see an emission feature at $\sim 2\ \mu$m which is similarly well-explained by He~I at 2.058~$\mu$m at the same velocity offset. There is an expected He~I feature at 1.083~$\mu$m; however, this is blended with strong emission from C, Mg, and O, and we therefore are unable to claim a detection of this feature. The offset in central velocity ($\sim + 1500$ km/s) implies an asymmetric emission profile. The maximum He~I velocity ($\sim 5000$~km\,s$^{-1}$) is slow compared to the SN ejecta velocity of $\sim 10,000$~km\,s$^{-1}$ at this epoch \citep{MartinCarrillo2026}, suggesting that the He~I emission arises from the interaction of the SN ejecta with the He-rich winds from the progenitor star. 

The detection of He~I in SN~2026gzf is in line with a growing sample of He~I detections (albeit all weak absorption features) in SNe Ic/Ic-BL \citep[e.g.,][]{Shahbandeh2022, Rastinejad2025}.  
Strong He~I absorption was detected in SN~2008D \citep[e.g., ][]{Soderberg2008, Modjaz2009, Malesani2009}, the only other SN Ib/c to have an unambiguous detection of X-ray SBO emission. The blurring of supernova classification has led to the ``SN Ib/c'' amalgamation, such that objects initially classified as SN~Ic can show strong helium, sometimes even being reclassified as SN~Ib \citep[e.g., SN~2023dbc][]{Yamanaka2026, Shrestha2026}. However, a critical factor for SN~2026gzf and SN~2008D is that both of these objects were initially classified as SNe~Ic-BL \citep{Mazzali2008}, distinguishing them from more ``normal'' SN~Ib/c. That they both also show SBO emission strengthens their association.

The strong detection of He~I in SNe 2008D and 2026gzf could imply that the strength/presence of SN SBO emission is anti-correlated to the amount of He stripping happening to the progenitor. The late-time detection of He~I in SN~2026gzf \citep[compared to the earlier time possible weak absorption, ][]{Rastinejad2026}, as well as the predicted He~I emission in late-phase modeling of stripped envelope SNe \citep[e.g., ][]{vanBaal2024,Dessart2025,Barmentloo2026} indicates that late-phase NIR observations will be important in constraining the amount of He present in SNe Ic.

\subsubsection{Searching for $r$-process lines} 
\label{subsubsec:rprocess}
\begin{figure*}
    \centering
    \includegraphics[width=\textwidth]{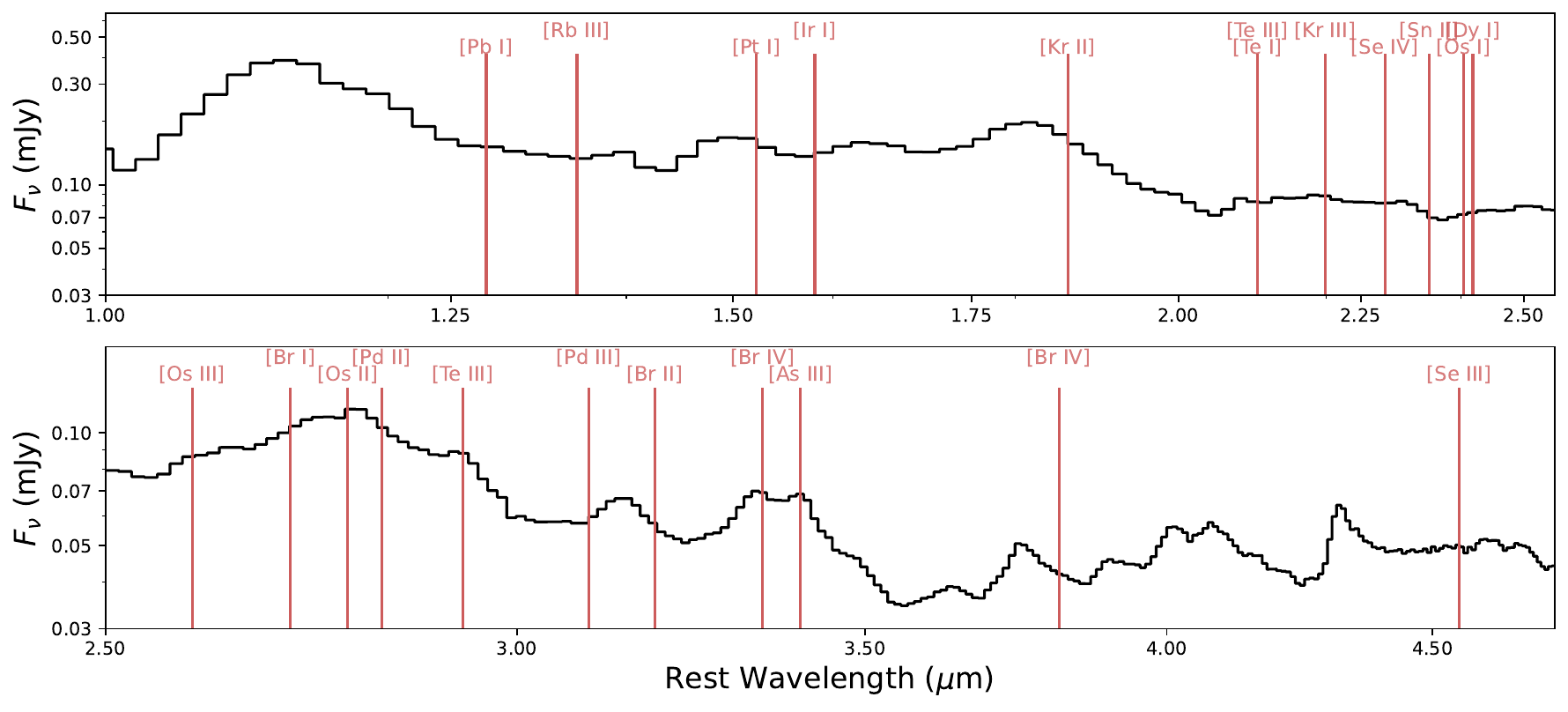}  
    \caption{The SN~2026gzf JWST spectrum overlayed with all the prominent $r$-process lines identified and presented in Table 3 in \cite{Ricigliano_2025} (red dashed lines). Some $r$-process IDs, such as [Te III] at $2.929\ \mu$m and [As III] at $3.401\ \mu$m, align with observed emission features. We discuss the feasibility of these as line IDs in Section \ref{subsubsec:rprocess}.}
    \label{fig:all_rprocess}
\end{figure*}

SNe Ic-BL have been proposed as an alternative astrophysical site for $r$-process element production to binary neutron star mergers \citep{Siegel_2019, Brauer2021, Barnes_2022, Ricigliano_2025}. Here we search for signatures of $r$-process elements in the NIRSpec spectrum. First, we compare the SN~2026gzf spectrum with the theoretical prediction of $r$-process element nucleosynthesis in SNe~Ic-BL by \cite{Ricigliano_2025}, shown in Figure~\ref{fig:all_rprocess}. We note that the model by \cite{Ricigliano_2025} is for a SN Ic-BL during the nebular phase, and in the case of SN~2026gzf, the JWST data presented here are not fully nebular.

\begin{figure*}
    \centering
    \includegraphics[width=\textwidth]{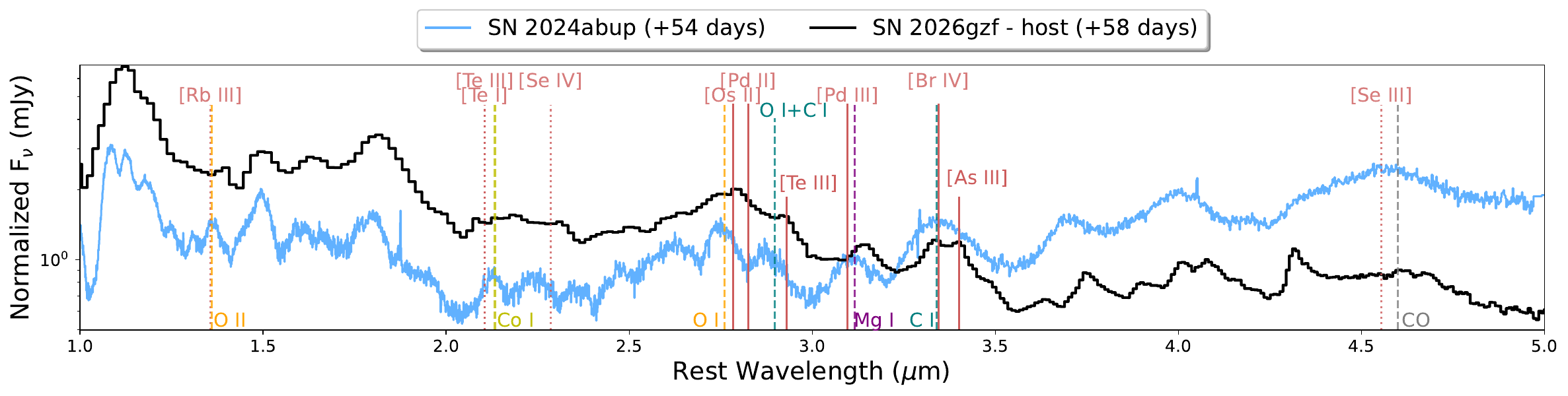}
    \caption{The host-subtracted SN~2026gzf spectrum (black) compared to the normal SN Ic-BL 2024abup \citep[blue,][]{Shrestha2026}.  Some predicted $r$-process lines that match emission features are marked; however, many of these features can also be explained by standard SN emission lines. We discuss the feasibility of these as line IDs in Section \ref{subsubsec:rprocess}.}
    \label{fig:rprocesslines}
\end{figure*}

From this comparison, we find a few potential matches between the predicted lines and features in the observed spectrum. Additionally, we compare SN~2026gzf with the potential $r$-process lines presented in SN~2024abup \citep{Shrestha2026}. The potential lines that align with SN~2026gzf features are marked by solid red lines in Figure~\ref{fig:rprocesslines}; ions identified in SN~2024abup but not present in SN~2026gzf are marked by dotted red lines. Non-$r$-process lines are marked in different-colored dashed lines. SN~2024abup shows several features that are not present in SN~2026gzf. We find two lines, [\ion{Te}{3}] ($2.929\ \mu$m) and [\ion{As}{3}] ($3.401\ \mu$m), which align with observed features in SN~2026gzf, but no similar bump is observed in SN~2024abup. We find that the observed feature in SN~2026gzf aligned with [\ion{As}{3}] is well-explained by Mg~I emission \citep{Dessart2025}. Further, the observed feature aligned with [\ion{Te}{3}] can similarly well-explained as a blend of emission from O, C, and [Ni II] (Figure \ref{fig:lineID}). We also do not observe [\ion{Te}{3}] lines in other parts of the spectrum of SN~2026gzf, even though the nebular comparison model predicts them at similar/detectable strengths, though it is likely that the line strength ratios are variable in time, i.e., the nebular phase ratios are not necessarily expected at our epoch \citep{Ricigliano_2025}. 

Given these caveats, it is difficult to confidently claim $r$-process emission for the identities of these features. The broad nature of the observed spectral features makes it difficult to separate the contribution of $r$-process and non-$r$-process ions. Observations during the nebular phase, where $r$-process emission is expected to be stronger and is better modeled \citep[e.g., ][]{Ricigliano_2025} may help to confirm or reject these possible $r$-process line identifications.

\subsection{MIR Comparison to 30 Dor}
\label{subsec:30Dor}

The MIR observation of SN~2026gzf shows a different spectral shape than SN~2024abup, despite being observed at similar epochs (Figure~\ref{fig:gzfvsabup}), and is a factor of $\sim 2$ brighter in flux at 5~$\mu$m when compared to the NIRSpec spectrum of SN~2026gzf (Figure~\ref{fig:wavelengthoverlap}). SN~2026gzf is coincident with a bright, star-forming region, and this region and the transient are co-located in the spatial axis of the MIRI spectrum (Figure \ref{fig:wavelengthoverlap}), meaning their spectral traces directly overlap.  This star-forming region is noted in numerous earlier works focused on SN~2026gzf \citep[e.g.,][]{MartinCarrillo2026, Rastinejad2026, Chen2026} and is seen in pre-explosion optical imaging. \cite{MartinCarrillo2026} present high-resolution optical imaging and IFU spectroscopy of this region and find that it is split into two regions, with SN 2026gzf appearing between them (see also Figure \ref{fig:wavelengthoverlap}).  Across the two regions and at the SN site, \cite{MartinCarrillo2026} find a metallicity $12 + \log{\text{(O/H)}} = 7.97 \pm 0.05$ using the O3N2 calibrator (see their Figure 5).  Further, \cite{MartinCarrillo2026} find extinction at the SN site to be consistent with zero, while each region has $E(B-V) \sim 1$ mag (or $A_V \sim 3.1$ mag, assuming $R_{V} = 3.1$).  Finally, \cite{Rastinejad2026} and \cite{Chen2026} report stellar masses of the combined regions of $\log_{10}(M_{*}/M_{\odot}) = 6.97^{+0.94}_{-0.07}$ and $8.09^{+0.23}_{-0.07}$, respectively.

\begin{figure}
    \centering
    \includegraphics[width=\linewidth]{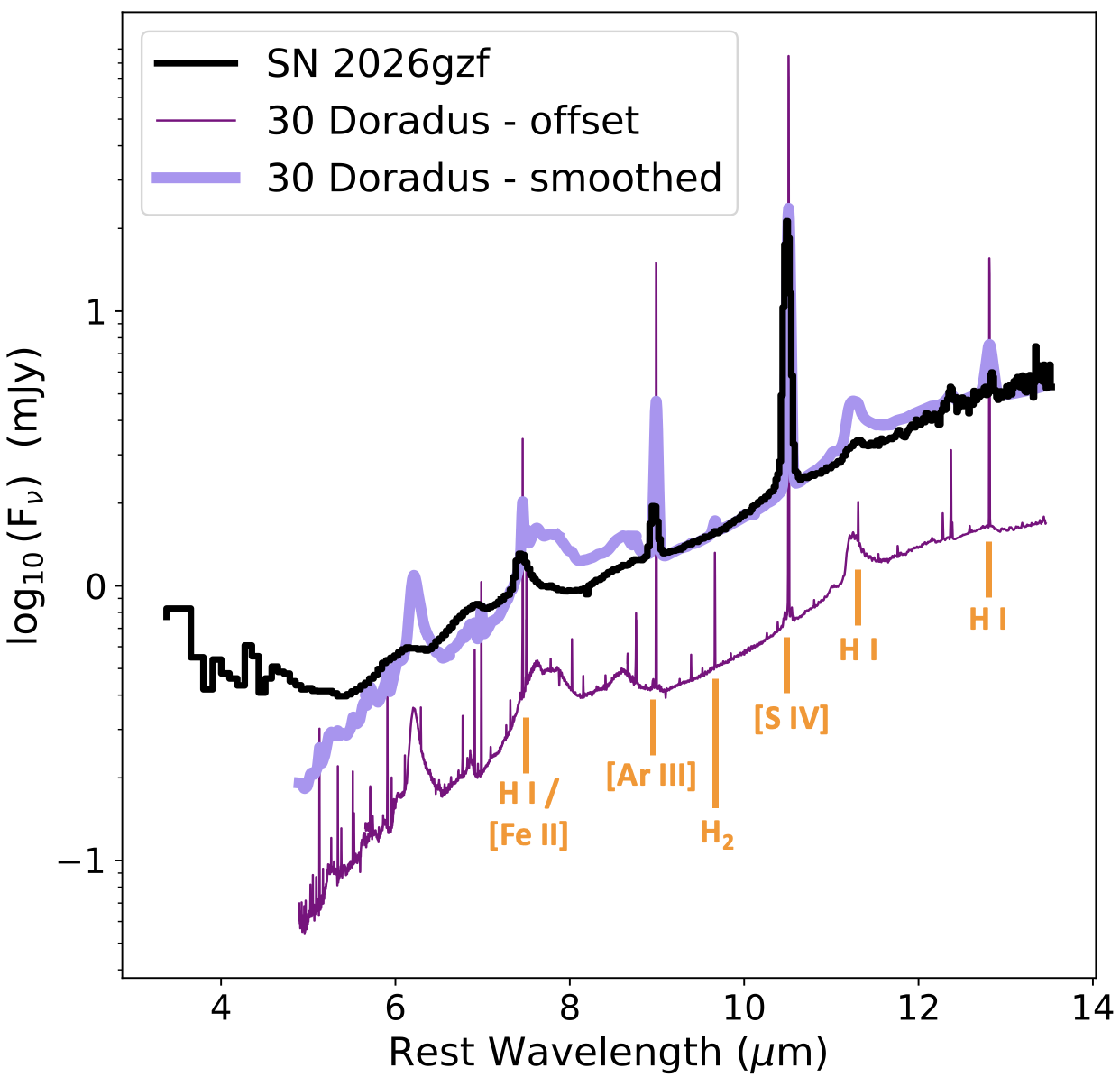}
    \caption{The star-forming region associated with SN 2026gzf (black) compared to the bright star-forming region, 30~Dor \citep[shades of purple, ][]{Zhang2025_30Doradus}. The dark purple shows the native resolution of the 30 Dor spectra and has been offset to show higher-resolution features. The lighter purple shows the same spectra smoothed to the resolution of the SN 2026gzf spectrum and scaled to match at 10~$\mu$m. There are numerous narrow emission features in common between the two sources, some of which are labeled in orange.}
    \label{fig:30Dor_lineIDs}
\end{figure}

30 Dor is one of the most well-known low-metallicity star-forming regions in the Large Magellanic Cloud (LMC), with an estimated stellar mass of $\sim 5 \times 10^5$ M$_{\odot}$ \citep{Meylan1993, Bosch2009}. 30~Dor also has spectroscopic JWST/MIRI observations \citep{Zhang2025_30Doradus}, which we compare to the MIR spectrum of SN~2026gzf in Figure~\ref{fig:30Dor_lineIDs}.  There are numerous emission features in common, including the bright line at $10.5\ \mu$m, which we identify as [S IV].  Following the identification of the bright, narrow features seen in 30~Dor from \cite{Zhang2025_30Doradus}, we identify the strong emission features seen in SN~2026gzf as [Ne~II]~12.81~$\mu\text{m}$, H~I~11.30~$\mu\text{m}$, [Ar~III]~8.99~$\mu\text{m}$, [Fe~II]~7.50~$\mu\text{m}$, and H~I~7.46~$\mu\text{m}$.  The main difference between the 30~Dor and SN~2026gzf spectra is the absence of PAH emission (the broad emission features at $\sim$ 6.2, 8, and 11.3 $\mu$m) in SN 2026gzf. 30~Dor has a metallicity of $12 + \log{\text{(O/H)}} = 8.25$ \citep{Lah_30Doradus}, higher by 0.30 dex than that observed in the region coincident with SN~2026gzf \citep{MartinCarrillo2026}. PAH emission strength is known to correlate with metallicity \citep[e.g., ][]{Engelbracht2005, Shim2023}, so it is therefore unsurprising that emission from these features is not seen in the region coincident with SN~2026gzf. \citep{Shim2023} present a relation between the PAH mass fraction, $q_{PAH}$, and the gas-phase metallicity, Z where $q_{PAH} = (-240.5 \pm 45.5)\ +\ (28.3\pm5.3) \times Z$.  In this relation, $Z$ is reported as $12+\log(O/H)$ as measured from the O3N2 calibrator. When using $q_{PAH} = 0$ (so to be consistent with our non-detection of PAH emission), the equation returns an expected metallicity, Z = $8.5 \pm 2.3$.  This is consistent with the metallicity measurement of $12 + \log{\text{(O/H)}} = 7.97 \pm 0.05$ of the star-forming region associated with SN~2026gzf as reported by \cite{MartinCarrillo2026}.
 
\begin{figure*}
    \centering
    \includegraphics[width=\textwidth]{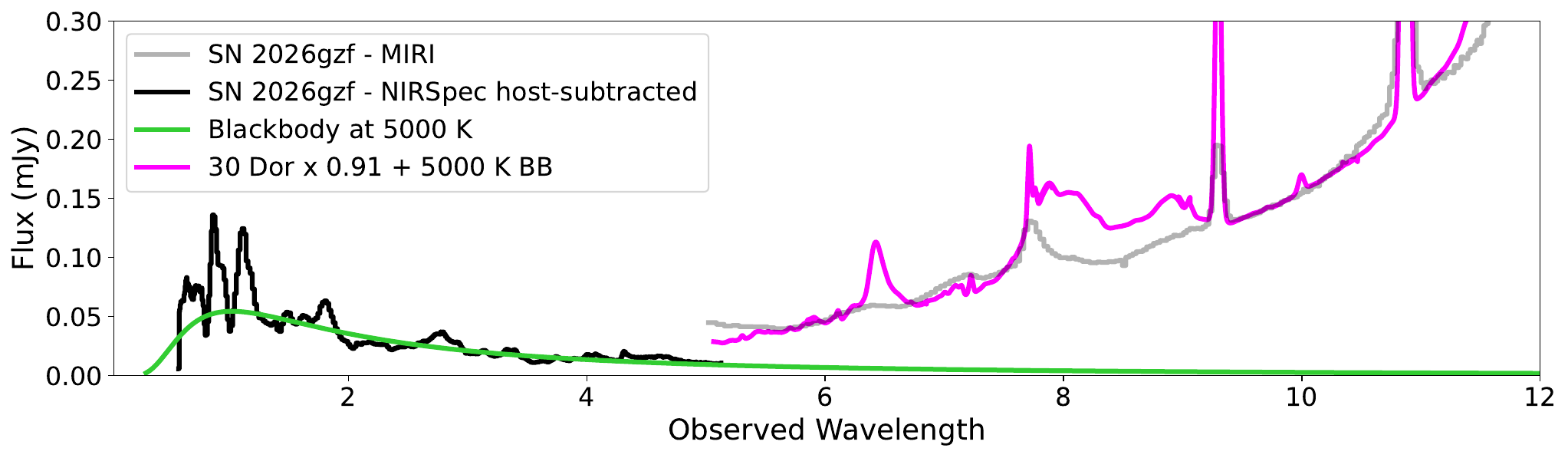}
    \caption{A blackbody at a temperature of 5000 K (lime green) and a summed model of 30 Dor plus the thermal blackbody (magenta).  These model spectra overlay the host-subtracted NIRSpec spectrum of SN 2026gzf (black) and the MIRI spectrum of the star-forming region coincident with SN 2026gzf (grey).  The summed spectrum provides a good fit for the spectral shape and flux offset of the observed MIRI spectrum.}
    \label{fig:BB_and_30Dor}
\end{figure*}

As shown in Figure~\ref{fig:30Dor_lineIDs}, the 30~Dor spectrum slightly under-predicts the flux seen in the MIRI spectrum associated with SN 2026gzf at the bluest end. As observed in SN~2024abup, emission from the SN is still expected to contribute to the MIRI spectrum. To approximate the expected MIR SN emission, we add a 5000~K blackbody to the 30~Dor spectrum and scale this combined spectrum to match the featureless continuum at $\sim 10~\mu$m.  We select a blackbody temperature of 5000~K as this is the inferred blackbody temperature from SED blackbody fitting to optical photometry at our observation epoch \citep[see Figure 3 in][]{MartinCarrillo2026}. We show the 5000~K blackbody and the combined spectrum compared to the host-subtracted NIRSpec and MIRI spectra from our observing program in Figure \ref{fig:BB_and_30Dor}. The combination of the blackbody approximation of the SN and 30 Dor spectra provides a good fit to the continuum of the observed MIRI spectrum.

\subsection{SN~2026gzf in Broader Context}
\label{subsec:broadercontext}

In the portion of the spectrum dominated by emission from the supernova, SN~2026gzf shows broad similarity to SN~2024abup. This implies that, at an epoch of $\sim 60$ d, the optical-NIR emitting regions in both explosions are broadly similar. A natural inference could be that the explosion mechanisms and/or progenitor star parameters (e.g., mass, radius, composition) are also broadly similar. SN~2026gzf is associated with the X-ray transient, EP260321a, which has been classified as SN SBO \citep[e.g.,][]{Yuan2026}.  \cite{ODwyer2026} report Swift-XRT (0.3–10~keV) observations of SN~2024abup at $t = 0.45 \pm 0.4$~d post-explosion, where the explosion date is estimated from an Arnett model fit to the optical light curve and report an X-ray luminosity upper limit of L$_{X, \text{ SN 2024abup}} < 1.9 \times 10^{39}$~erg~s$^{-1}$. At an epoch of $t = 0.45$~d post-explosion, \cite{Yuan2026} report an X-ray (0.3–10~keV) upper-limit for SN 2026gzf of L$_{X, \text{ SN 2026gzf}} < \sim 5 \times 10^{41}$~erg~s$^{-1}$ and a detection for SN~2008D of L$_{X, \text{ SN 2008D}} \sim 5 \times 10^{39}$~erg~s$^{-1}$.  The X-ray non-detection of SN~2024abup is therefore consistent with X-ray observations of X-ray SBO associated SNe. \cite{ODwyer2026} also report no gamma-ray events from Swift-BAT or Fermi-GBM with spatial or temporal coincidence to SN~2024abup, also consistent with the gamma-ray non-detections of SN~2026gzf and SN~2008D. The EP was operational at the time of explosion of SN~2024abup; however, there are not yet any publications with claims of an associated X-ray transient nor an X-ray upper limit. Finally, SN~2024abup is located behind a prominent dust lane within its host galaxy \citep{Shrestha2026}, which could have absorbed the soft X-ray emission expected from SN-SBO. While we find no evidence for SN-SBO emission in association to SN~2024abup, we cannot rule out the possibility that such emission occurred but was missed, either due to observational timing or sensitivity.  

GRB~171205A is a low-luminosity, long-duration GRB discovered at $z = 0.037$ with an associated SN Ic-BL, 2017iuk \citep{DElia2018, Izzo2019}. GRB~171205A/SN~2017iuk is a compelling comparison source to SN~2026gzf as it is at a similar redshift and is coincident with a resolved star-forming region \citep{Thone2024}.  The soft X-ray emission of GRB~171205 is best fit by a single power-law component, however, it is also
reasonably fit with an additional blackbody spectrum at $\sim 0.2-3$~keV peaking at a count rate of $\sim 4$~counts~s$^{-1}$~kev$^{-1}$ \citep{DElia2018}. The proposed X-ray blackbody spectrum seen in GRB~171205A is similar in energy range and luminosity to the X-ray spectrum observed with SN~2026gzf \citep{Yuan2026}. It is therefore possible that this proposed thermal X-ray emission could be SN SBO. The metallicity of the star-forming region coincident with GRB~171205A/SN~2017iuk is high when compared to other GRB local environments \citep{Thone2024}, which is different from the extremely low-metallicity star formation found at the site of SN~2026gzf \citep{MartinCarrillo2026}.

\section{Conclusion}

We present optical and JWST/NIRSpec and MIRI/LRS observations of EP260321a/SN~2026gzf at $\sim60$~d post-explosion. The MIRI observations of SN 2026gzf are dominated by emission from a coincident star-forming region which shows properties broadly similar to 30 Dor (a star-forming region in the LMC). The absence of PAH emission in the observed MIRI spectrum from our program, however, implies a lower metallicity than 30~Dor for this region. The observed MIRI spectrum is best explained as a sum of a 30-Dor-like star-forming region and a blackbody component at a temperature of 5000~K from the SN. Very late-phase observations of this field once the SN has faded below detectability could be used for template subtraction to better separate SN and star-forming region emission features in the observed MIRI spectrum.

The NIRSpec observations are dominated by emission from the SN and show many similarities to that of SN~2024abup, especially from $\sim 0.8-3~\mu$m.  From $\sim 3 -5~\mu$m, the sources continue to share spectral features, however SN~2024abup has a brighter continuum, which we attribute to its location behind a dust lane of its host galaxy \citep{Shrestha2026}. In the SN~2026gzf spectrum, we identify several permitted and forbidden emission features.

We identify emission from He~I at $2.058\ \mu$m and $4.295\ \mu$m. While He~I is also predicted at 1.083 $\mu$m, blending from C, Mg, and O emission prevents a robust detection of this feature. For the two detected He~I features, we find a best-fit central velocity of $\sim +1500$ km/s and a FWHM of $\sim 2000$~km~s$^{-1}$. This moderate velocity offset implies an asymmetric emission profile, likely arising from interaction between the SN ejecta and remnant winds from the progenitor star.

We also tentatively identify CO emission at $\sim 4.6\ \mu$m. If confirmed (e.g., with a later phase detection or from detailed modeling), this would be the second such detection of CO in a SN Ic-BL, after the detection in SN~2024abup \citep{Shrestha2026}. CO can also be associated with dust formation. It is therefore possible that we may see newly formed dust in later-phase observations of SN~2026gzf.

We find some emission features unique to SN~2026gzf that are coincident with emission expected from $r$-process nucleosynthesis; however, these lines can also be explained as arising from standard SN nucleosynthesis. Different $r$-process elemental abundance patterns are observed in SNe~2024abup and 2026gzf, which could indicate that these features are likely not from $r$-process lines. Later phase observations in the NIR, when $r$-process nucleosynthetic yields are expected to be stronger and are better modeled \citep{Ricigliano_2025}, may be more constraining for the hypothesis of $r$-process nucleosynthesis in SNe~Ic-BL. We therefore encourage further observations of SNe Ic-BL in the NIR and nebular phase. Additionally, the public High-Latitude Time-Domain Survey on the Roman Observatory is expected to return late-time light-curves and spectral energy distributions for $\sim 250$ SNe Ic-BL \citep{Pessi2025, Rose2025}. This large sample may provide the statistics necessary to robustly constrain the $r$-process nucleosynthesis contribution of SNe Ic-BL.

\section{Acknowledgments}
We thank Christa Gall, Wynn Jacobson-Gálan, Dan Kasen, Daniele Malesani, Melissa Shabandeh, and Jean Somalwar for useful conversations about this source. We thank Jennifer Lotz and the team at the Space Telescope Science Institute for their approval of these DDT observations.  We thank Sarah Kendrew, Nimisha Kumari, and Alison Vick for their contributions planning and scheduling the JWST observations. This work is based on observations made with the NASA/ESA/CSA JWST. The data were obtained from the Mikulski Archive for Space Telescopes at the Space Telescope Science Institute, which is operated by the Association of Universities for Research in Astronomy, Inc., under NASA contract NAS 5-03127 for JWST. These observations are associated with JWST program ID: DD 12602. Support for this program at Rutgers University was provided by NASA through grant JWST-GO-12602.002-A. 

H. S. acknowledges partial salary support from a Moore Foundation Postdoctoral Fellowship Grant to Rutgers University. M. S. acknowledges funding from the Australian Research Council (ARC) Centre of Excellence CE230100016. L.A.K. is supported by NASA through an NHFP Hubble Fellowship grant HF2-51579.001-A awarded by STScI. S. H. thanks the LSST-DA Data Science Fellowship Program, which is funded by LSST-DA, the Brinson Foundation, the WoodNext Foundation, the Research Corporation for Science Advancement Foundation, and Kevin Wells; her participation in the program has benefited this work. S. W. J. gratefully acknowledges support from a Guggenheim Fellowship. Ground-based supernova research at Rutgers University is supported in part by NSF award 2407567. J. C. R. was supported by NASA through the NASA Hubble Fellowship grant \#HST-HF2-51587.001-A awarded by the Space Telescope Science Institute, which is operated by the Association of Universities for Research in Astronomy, Inc., for NASA, under contract NAS5-26555. Time-domain research by the University of Arizona team and D.J.S. is supported by National Science Foundation (NSF) grants 2308181, 2407566, and 2432036. M. A. is supported by NASA under award number 80GSFC21M0002 and by Las Cumbres Observatory through NSF grant AST-2308113. B.H. acknowledges support in part from a University of Arizona NASA Space Grant Fellowship. A. J. acknowledges funding by the Knut and Alice Wallenberg Foundation, project ``Gravity Meets Light," and the Swedish Research Council, grant number 2025-08386. B. M. acknowledges support from the ARC through Discovery Projects DP240101786 and DP260104967. J. V. is supported by NKFIH-OTKA Grant K-142534.

A major upgrade of the Kast spectrograph on the Shane 3 m telescope at Lick Observatory, led by Brad Holden, was made possible through gifts from the Heising-Simons Foundation, William and Marina Kast, and the University of California Observatories. Research at Lick Observatory is partially supported by a generous gift from Google. Based on observations obtained at the Southern Astrophysical Research (SOAR) telescope, which is a joint project of the Minist\'{e}rio da Ci\^{e}ncia, Tecnologia e Inova\c{c}\~{o}es (MCTI/LNA) do Brasil, the US National Science Foundation’s NOIRLab, the University of North Carolina at Chapel Hill (UNC), and Michigan State University (MSU). This work uses data from observations collected by the Stargate collaboration at the European Southern Observatory and at the ESO Telescopes at the La Silla Paranal Observatory under programme ID 114.27PZ (PIs: N. Tanvir, S. Vergani, D. Malesani). This work made use of Astropy: \footnote{https://www.astropy.org} a community-developed core Python package and an ecosystem of tools and resources for astronomy \citep{astropy:2013, astropy:2018, astropy:2022}.

This research was supported in part by grant NSF PHY-2309135 to the Kavli Institute for Theoretical Physics (KITP). This manuscript benefited from discussions and collaboration made possible at the ``Enigmatic Explosions: Observations, Modelling, and Microphysics of Extreme Transients" program at KITP.

\facilities{JWST/NIRSpec+MIRI, Lick, SOAR}

\software{Astropy \citep{astropy:2013, astropy:2018, astropy:2022}}

\bibliography{myrefs}
\bibliographystyle{aasjournalv7}

\end{document}